\documentclass[runningheads]{llncs}
\usepackage[T1]{fontenc}
\usepackage{newtxtext}
\usepackage[varvw]{newtxmath}
\usepackage{amsmath}
\usepackage{booktabs,graphicx,float}
\usepackage{xcolor}
\definecolor{RevisionBlue}{RGB}{20,60,135}
\newcommand{\rev}[1]{#1}
\usepackage{hyperref}
\hypersetup{hidelinks,
 pdfauthor={Albert Nasybullin; Artem Tuzov; Artem Mikhailin; Anna Gromova; Dmitrii Vizitei},
 pdftitle={Simulation-free calibration for detecting common structure in correlation-based PCA}}
\newcommand{\lmax}{\lambda_{\max}}
\newcommand{\neff}{n_{\mathrm{eff}}}
\newcommand{\FPR}{\mathrm{FPR}}

\providecommand{\Description}[1]{}
\begin{document}
\title{Simulation-free calibration for detecting common structure in correlation-based PCA}
\titlerunning{Calibrating common-structure detection in PCA}
\author{Albert Nasybullin\textsuperscript{*} \and
Artem Tuzov\textsuperscript{*} \and
Artem Mikhailin \and Anna Gromova \and Dmitrii Vizitei}
\authorrunning{A. Nasybullin et al.}
\institute{Innopolis University, Innopolis, Russian Federation\\
\email{levshaazz@gmail.com, a.tuzov@innopolis.university}\\
\textsuperscript{*}Corresponding authors.}
\maketitle

\begin{abstract}
Johnstone's finite-sample threshold is conservative when applied unchanged to
correlation-based PCA. At nominal level 1\%, the rank-correlation test rejected only
0--0.165\% of independent null windows across 18 configurations. We retain the
Tracy--Widom threshold's form but use $\neff=w(1+3.581/K)$. A spectral moment identity
motivates the $1/K$ form; the constant $3.581$ is empirical. \rev{At nominal
1\%, realized levels across nine previously untested geometries ranged from
0.905\% to 1.225\% in the first validation run.} On the reference grid at
nominal $10^{-4}$, realized rank levels were $0.70$--$1.13$ times nominal. The
correction avoids simulating a null threshold for every tested geometry, but its
calibration has limits: Pearson correlations in an open metabolomics dataset
failed the nominal level, and serial dependence required matched prewhitening in
the tested autoregressive settings.
\end{abstract}

\begin{figure}[!ht]
\centering
\includegraphics[width=\textwidth]{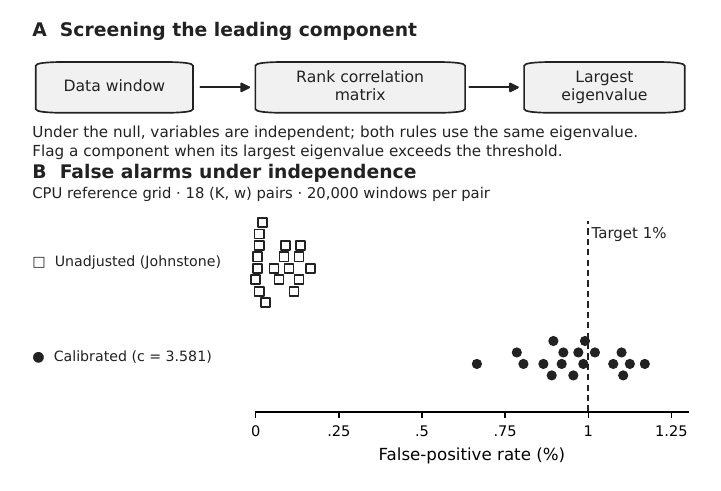}
\Description{Panel A shows an observation window, its rank-correlation matrix and its largest eigenvalue. The accompanying text explains that both rules compare this statistic with a threshold. Under the independence null, panel B shows 18 CPU false-positive-rate points per method, one for each combination of variable count and window length, based on 20,000 windows per configuration. Both rows use the same linear false-positive-rate percent axis starting at zero; a vertical line marks the nominal 1 percent target. The calibrated median is 0.9625 percent, not exactly nominal.}
\caption{\rev{Screening the leading component of a rank-correlation matrix. Both rules compare the same largest eigenvalue with different thresholds. Each point shows the false-positive rate for one of 18 combinations of window length and number of variables under the independence null (CPU reference grid, 20,000 windows per configuration). Both methods share a linear false-positive-rate axis in percent; the vertical line marks the nominal 1\% target.}}
\label{fig:graphical-overview}
\end{figure}

\section{Introduction}
At a nominal 1\% level, an unchanged covariance-based threshold flagged only
0--0.165\% of independent rank-correlation windows across 18 tested sizes. The
threshold is too high for these correlation matrices, so a weak common factor can
be missed. We ask whether the leading principal component can be screened with a
deterministic threshold that attains its stated false-alarm level without new null
simulations for every window shape. \rev{In an unsupervised preprocessing pipeline,
removing variables or observations changes the dimensions of the correlation matrix
and hence the threshold used to screen its leading component.}

Johnstone's Tracy--Widom approximation and finite-sample constants were derived
for white Gaussian covariance matrices~\cite{johnstone2001,tracy1996}.
\rev{El Karoui studied convergence rates with improved centring and scaling for
complex white Wishart matrices~\cite{elkaroui2006}. Johnstone and Paul review
the broader implications of high-dimensional asymptotics for PCA~\cite{johnstonepaul2018}.}
Pearson standardization and rank transformation instead produce correlation matrices with
diagonal exactly one. The limiting Tracy--Widom law also holds for correlation
matrices~\cite{bao2012,pillai2012}, but that limit does not supply the finite-sample
threshold needed here. Published tables for autoscaled data and parametric
bootstrap methods address the gap through empirical calibration
\cite{saccenti2011,forkman2019}.

We retain Johnstone's threshold form with $\neff=w(1+3.581/K)$, where $w$
is the number of rows and $K$ the number of variables. A spectral moment identity
motivates $1/K$ but leaves the constant empirical. \rev{A unit-diagonal ablation
identifies a major source of the calibration error. Tests on new matrix dimensions
and at small nominal levels quantify the accuracy of the frozen correction. In one
simulated factor model, detection probabilities differed by up to 30.7 percentage
points at the same nominal 1\% level. The two thresholds had different realized
false-positive rates.}

\section{Setting, threshold and evaluation}
\label{sec:methods}
A window $X\in\mathbb{R}^{w\times K}$ contains $w$ observations of $K$ variables. The
null assumes independence across columns and, unless dependence is explicitly introduced,
independent identically distributed rows. The Pearson pipeline centres each column and
divides it by its Euclidean norm. The rank pipeline first replaces observations by their
ranks and applies the same normalization. In both cases $R=X_s^\top X_s$ has diagonal one,
trace $K$, and test statistic $\lmax(R)$. Continuous null margins have no ties; for discrete
data we require average ranks and nonconstant columns.

Johnstone's centring and scaling constants on the covariance scale are
\begin{align}
 \mu(n,K)&=\frac{(\sqrt{n-1}+\sqrt K)^2}{n},\label{eq:mu}\\
 \sigma(n,K)&=\frac{(\sqrt{n-1}+\sqrt K)
 (1/\sqrt{n-1}+1/\sqrt K)^{1/3}}{n}.\label{eq:sigma}
\end{align}
The unadjusted threshold is $\mu(w,K)+\sigma(w,K)q_{1-\alpha}$, where $q_{1-\alpha}$ is
a Tracy--Widom quantile. Our calibrated threshold is
\begin{equation}
 t_\alpha=\mu(\neff,K)+\sigma(\neff,K)q_{1-\alpha},
 \qquad \neff=w(1+c/K),\quad c=3.581.
 \label{eq:threshold}
\end{equation}
Reject independence when $\lmax(R)>t_\alpha$. Useful quantiles are $2.0234$ at
$\alpha=0.01$, $3.2722$ at $0.001$, and $4.3594$ at $0.0001$. Once a quantile has been
tabulated, evaluating the threshold requires no simulation; calculating $R$ and its
largest eigenvalue remains part of the screening pipeline.

We measure the realized level $\FPR$ as the fraction of simulated null windows exceeding
a threshold. Across configurations the primary error measure is
\begin{equation}
 L=\operatorname*{median}_{(K,w)}\left|\log(\FPR/\alpha)\right|,
 \label{eq:metric}
\end{equation}
with rates floored at $10^{-6}$. Equal multiplicative excesses and deficits have equal
error, and errors of opposite signs do not cancel. Even an exact threshold gives positive
observed error. Its approximate median noise floor is
$0.6745\sqrt{(1-\alpha)/(N\alpha)}$, or $0.047$ at $N=20\,000$, $\alpha=0.01$.
This approximation describes finite evaluation noise, not uncertainty in the threshold.

The reference grid is $K\in\{5,8,12,20,30,45\}$ crossed with
$w\in\{100,200,400\}$, with $N=20\,000$ Gaussian windows per configuration and seeded
streams. CPU/NumPy and GPU/PyTorch implementations use double precision and different
random number generators. We integrate the Painlev\'e II representation of the
Tracy--Widom law, validate it against Johnstone's published percentiles and Chiani's
approximation~\cite{chiani2014}, and independently check the far-tail probabilities by
Fredholm determinant quadrature. At the three quantiles above the relative tail-probability
discrepancy is below $10^{-4}$. Independent implementations share analysis code and do not
constitute fully independent software replications.

\section{The diagonal constraint and the correction}
\label{sec:correction}
On the reference grid the unadjusted rank threshold is below nominal in every
configuration. No rejection occurs in $20\,000$ windows at $(K,w)=(5,400)$; its 95\%
Wilson upper bound is $1.9\times10^{-4}$. The largest observed level is $0.00165$ at
$(45,200)$. Thus the observed error is one to two orders of magnitude. A precise ratio
at a cell with zero or one event would imply more tail resolution than the sample provides.
Ma's refinement~\cite{ma2012} raises the level by a factor of one to three and remains
conservative. Under a one-factor alternative, the unadjusted threshold loses up to
$30.7$ percentage points of detection probability relative to the corrected one
($(K,w)=(10,100)$, factor strength $0.08$). The comparison uses nominal $0.01$ for both
thresholds; it shows the consequence of miscalibration rather than a comparison at equal
realized false-alarm rates. \rev{At a fixed geometry, both rules rank windows by
the same largest eigenvalue; varying their thresholds therefore traces the same
ROC curve. The 30.7-percentage-point difference is between operating points at
a common nominal level, not a size-matched power advantage.}

\begin{figure}[H]
 \centering
 \includegraphics[width=\textwidth]{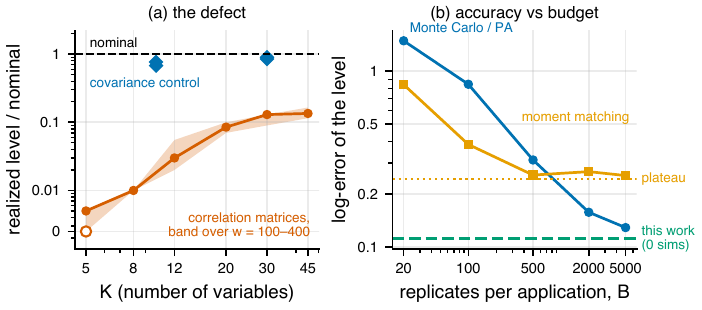}
 \Description{Two line plots. On the left, unadjusted rank-correlation false-alarm levels are far below nominal, while the covariance control is near nominal. On the right, Monte Carlo error falls as its simulation budget grows, moment matching plateaus, and the frozen correction has a fixed lower error without simulation.}
 \caption{(a) Unadjusted rank-correlation level on the reference grid as a multiple of nominal
 $0.01$; lines are medians over the three window lengths and bands their ranges. The covariance
 control uses the matrix class of Johnstone's approximation. A zero-event cell is hollow.
 (b) Threshold error against simulation budget on nine evaluation configurations; four share
 their geometry with the original fitting grid, but all use fresh draws.}
 \label{fig:calibration}
\end{figure}

To isolate the effect, we compared covariance with known unit variances, that same
matrix with its diagonal replaced by ones, Pearson correlation and rank correlation.
Table~\ref{tab:ladder} gives the constant each statistic requires. The covariance
control needs median $c=0.32$; setting the diagonal to one raises it to $3.28$.
This accounts for about $95\%$ of the rank correction, and $81$--$92\%$ of the Pearson
correction after subtracting the covariance control. Per-configuration constants estimated
from $10\,000$ windows have noise of about $0.2$--$0.4$, so these shares are approximate.
The intervention identifies the diagonal constraint as the dominant cause in the tested
Gaussian settings; it does not imply distribution-free Pearson calibration.

\begin{table}[H]
 \caption{Constants required by four matrix statistics ($10\,000$ windows per cell).
 The diagonal intervention acts on covariance entries; it is not a normalization of them.}
 \label{tab:ladder}
 \centering\setlength{\tabcolsep}{4pt}\begin{tabular}{rrcccc}\toprule
 $K$ & $w$ & Covariance & Diagonal set to one & Pearson & Rank \\\midrule
 10 & 200 & 0.312 & 3.451 & 3.756 & 3.625 \\
 10 & 400 & 0.329 & 3.354 & 3.611 & 3.392 \\
 30 & 200 & 0.171 & 3.023 & 3.687 & 3.496 \\
 30 & 400 & 0.486 & 3.203 & 3.468 & 3.266 \\\bottomrule
 \end{tabular}
\end{table}

An exact identity suggests the correction's form. For independent Gaussian Pearson
columns, and for independent continuous ranked columns,
$\mathbb{E}\operatorname{tr}R^2=K+\frac{K(K-1)}{w-1}$, since each off-diagonal correlation
has mean zero and variance $1/(w-1)$~\cite{schott2005}. For ranks the identity follows
from independent uniformly random permutations of $1,\ldots,w$. For an uncentred Gaussian
covariance matrix with known unit variances and denominator $n$, the corresponding moment
is $K+K(K+1)/n$. Equating the excesses gives
\begin{equation}
 n=(w-1)\frac{K+1}{K-1},\qquad
 n/w=1+2/K+O(K^{-2}+w^{-1}).
 \label{eq:moment}
\end{equation}
Patterson et al.~\cite{patterson2006} already used spectral moment matching to obtain
an effective number of markers; at the present null expectation their estimator gives
this same expression. The moment device is therefore prior work. Here it motivates
$1/K$, while the contribution is calibration on the upper tail and its validation.

The step from the spectral moment to the extreme-eigenvalue threshold is heuristic:
the moment value $c=2$ is too small. Fitting six candidate forms on $K\in\{8,20,45\}$
and testing on $K\in\{5,12,30\}$ gives $L=0.082$ for $w(1+c/K)$, $0.696$ for
$w(1+c/\sqrt K)$, and $1.094$ for the parameter-free $w(K+1)/(K-1)$ approximation.
An extra $K/w$ term does not improve the score. The constants that match the mean,
$0.99$ quantile and standard deviation of $\lmax$ have medians $2.69$, $3.66$ and
$7.27$, ordered this way in every reference configuration. One scalar cannot align
the entire distribution, and we do not claim a theorem for $3.581$.

\section{\texorpdfstring{\rev{Calibration, uncertainty and transfer}}{Calibration, uncertainty and transfer}}
\label{sec:provenance}
\rev{The constant $3.581$ was fitted once on an exploratory grid by minimizing mean
squared log level error at $\alpha=0.01$, using $20\,000$ ranked Gaussian windows
per configuration, then frozen.
Four of nine later evaluation geometries and eight of thirty published-table
comparison geometries overlap that grid, although their draws are fresh.
The nine new-grid geometries do not overlap it. Fit and protocol details are in the
\hyperref[sec:fit]{Supplementary Notes}, Sections S1--S3.}

\rev{Refitting this loss on the reference grid gives $3.70$ on the CPU and $3.67$ on the GPU.
The 95\% window-bootstrap intervals $[3.61,3.75]$ and $[3.59,3.71]$ exclude $3.581$.
The configuration-bootstrap intervals $[3.57,3.78]$ and $[3.57,3.71]$ include it. These describe the later grid, not uncertainty from the original fit.
The source of the shift remains unresolved.}

\begin{figure}[H]
 \centering\includegraphics[width=\textwidth]{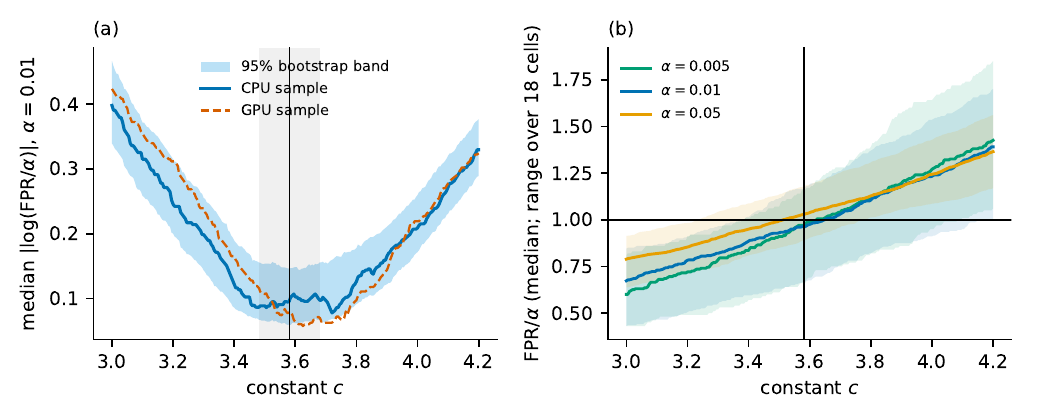}
 \Description{Two plots of sensitivity to the fitted constant. CPU and GPU error curves have a broad minimum near the frozen value 3.581. Median realized false-alarm levels rise with the constant, while the range over configurations is visibly wider than changes in the median.}
 \caption{Sensitivity on the reference grid. Left: error at $\alpha=0.01$ on independently
 generated CPU and GPU samples. The shaded bootstrap band is the central 95\% of errors on
 resampled windows; its upward shift means it is not a confidence interval for the original
 curve. Right: median and range of realized over nominal level. The line marks $c=3.581$.}
 \label{fig:sensitivity}
\end{figure}

\rev{At $\alpha=0.01$, changing $c$ by $0.1$ moves the median realized level by
$4$--$7\%$ and a single configuration by up to $11\%$ (Fig.~\ref{fig:sensitivity}).
Window length matters: fitting only $w=100$ gives $3.77$--$3.88$, versus
$3.49$--$3.53$ at $w=400$; transfer to the other length gives $L=0.15$--$0.23$.
A single constant is a practical compromise. These analyses reuse inspected samples
and are not preregistered; detailed sensitivity scores are in Supplementary Notes S1.}

A grid with new shapes, $K\in\{7,16,37\}$ and $w\in\{130,320,640\}$, had two
criteria declared before its first run: $L$ within $0.102\pm0.080$ and
$\max|\FPR-0.01|\le0.006$. Both were met: the first GPU run gave $L=0.0998$
and maximum deviation $0.00225$; a later CPU replication gave $0.054$ and
$0.0029$. \rev{These were broad transfer checks: $L$ was allowed to range from
$0.022$ to $0.182$. At nominal 1\%, realized levels across the nine geometries
ranged from 0.905\% to 1.225\% on the GPU and from 0.900\% to 1.290\% on the CPU.
Both maxima occurred at the longest tested window, $w=640$. The criteria were
recorded in the analysis notebook before the first run. The declaration was not
independently timestamped in version control.}

We also evaluated the published centring and scaling tables of Saccenti et al.
\cite{saccenti2011} on thirty preselected configurations. The thresholds from their
tables realize $0.0098$--$0.0146$ at nominal $0.01$ (median $L=0.21$), while the
frozen formula gives $0.0071$--$0.0113$ ($L=0.09$), at least as close to nominal in
25 of 30 cells. Nine cells are outside the tables' stated range, $10\le n,p\le200$;
restricted to that range, the formula is at least as close in 18 of 21.
\rev{The comparison is independent of their fitted tables, but its expectation was
informed by earlier moment-matching tests (Supplementary Notes S2).}

\section{Accuracy and the cost of simulated thresholds}
\label{sec:budget}
\rev{Horn's parallel analysis~\cite{horn1965,buja1992} and direct Monte Carlo estimate
the full null quantile. Moment matching estimates centre and scale with the
Tracy--Widom shape~\cite{saccenti2011,turgeon2018}; its error remains $0.24$--$0.27$
as the budget grows (Table~\ref{tab:methods}). Randomized augmentation restores a
Wishart construction through random column lengths~\cite{johnstone2001,marino2017},
but can change decisions on unchanged data. Its reported error, $0.31$, is from the
corrected rerun documented in Supplementary Notes S2. The unadjusted approximations
and frozen correction need no null simulation.}

We compared these routes on the nine evaluation configurations described above at nominal
level $0.01$. Monte Carlo thresholds are scored per replicate,
so their randomness is included. The frozen formula gives $L=0.109$ versus $0.129$
for Monte Carlo with 5000 replicates. A paired bootstrap of their error difference
gives median $-0.031$, with 95\% interval $[-0.082,0.094]$; the formula is closer to
nominal in six of nine configurations. This does not demonstrate superiority or
statistical equivalence under a prespecified equivalence margin: the difference is
unresolved at this sample size. In the worst configuration on this common evaluation
sample, $(5,200)$, the formula realizes $0.0074$ ($L=0.31$), and Monte Carlo has
error $0.21$. At $\alpha=0.05$, Monte Carlo with 5000 replicates ($L=0.047$) and exact
moment matching ($0.062$) both outperform the formula ($0.093$).

\begin{table}[H]
 \caption{Median threshold error at $\alpha=0.01$ on nine evaluation configurations.
 Four overlap the original fitting geometries. The augmentation row comes from a
 separate corrected run; the other rows share the evaluation sample.}
 \label{tab:methods}\centering\setlength{\tabcolsep}{4pt}
 \begin{tabular}{lcc}\toprule
 Method & Simulations per configuration & $L$ \\\midrule
 Monte Carlo / parallel analysis & 5000 & 0.129 \\
 Johnstone, unadjusted & none & 3.22 \\
 Ma, unadjusted & none & 2.81 \\
 Moment matching & $\ge500$ & 0.24--0.27 \\
 $\chi^2$ augmentation~\cite{johnstone2001,marino2017} & none & 0.31 \\
 Frozen correction & none & 0.109 \\\bottomrule
 \end{tabular}
\end{table}

The advantage of avoiding simulation grows at smaller nominal levels, where Monte Carlo
thresholds become noisy. For a continuous null distribution, a threshold set by its $k$th order statistic
from $B$ independent draws has realized level
$\operatorname{Beta}(B+1-k,k)$, with $k=\lceil(1-\alpha)(B+1)\rceil$ when this
index is at most $B$. This gives the scale of Monte Carlo threshold noise without
simulating each competing calibration. A relative standard error of about $30\%$
requires roughly $10/\alpha$ replicates. The exact Beta law assumes continuity;
for finite ranked windows the spectrum has discrete support, so its use for the
rank pipeline is an approximation at the resolution of these experiments.

We tested the frozen formula on the 18 reference configurations with $4\times10^6$
null windows per configuration for ranks and $2\times10^6$ for Gaussian Pearson
correlations. Table~\ref{tab:tail} reports realized levels and equivalent Monte Carlo
budgets. \rev{Predictions were committed before the full runs, but one distributional
hypothesis was revised after pilot data; the protocol was therefore partly pilot-informed
(Supplementary Notes S3).}

\begin{table}[H]
 \caption{Far-tail calibration. Ranges are over 18 configurations.
 $B_*$ is the approximate Monte Carlo budget with the same median observed error,
 including the evaluation noise of each pipeline. These are grid-level comparisons.}
 \label{tab:tail}\centering\setlength{\tabcolsep}{4pt}
 \begin{tabular}{lccccc}\toprule
 Pipeline & $\alpha$ & Median $\FPR/\alpha$ & Range & $L$ & $B_*$ \\\midrule
 Rank & $10^{-2}$ & 1.00 & 0.82--1.14 & 0.085 & $6.8\times10^3$ \\
 & $10^{-3}$ & 0.94 & 0.76--1.14 & 0.088 & $6.7\times10^4$ \\
 & $10^{-4}$ & 0.94 & 0.70--1.13 & 0.117 & $4.1\times10^5$ \\
 Pearson & $10^{-2}$ & 1.00 & 0.80--1.12 & 0.084 & $6.8\times10^3$ \\
 & $10^{-3}$ & 0.94 & 0.74--1.10 & 0.093 & $6.1\times10^4$ \\
 & $10^{-4}$ & 0.88 & 0.63--1.16 & 0.142 & $2.8\times10^5$ \\\bottomrule
 \end{tabular}
\end{table}

\begin{figure}[H]
 \centering\includegraphics[width=\textwidth]{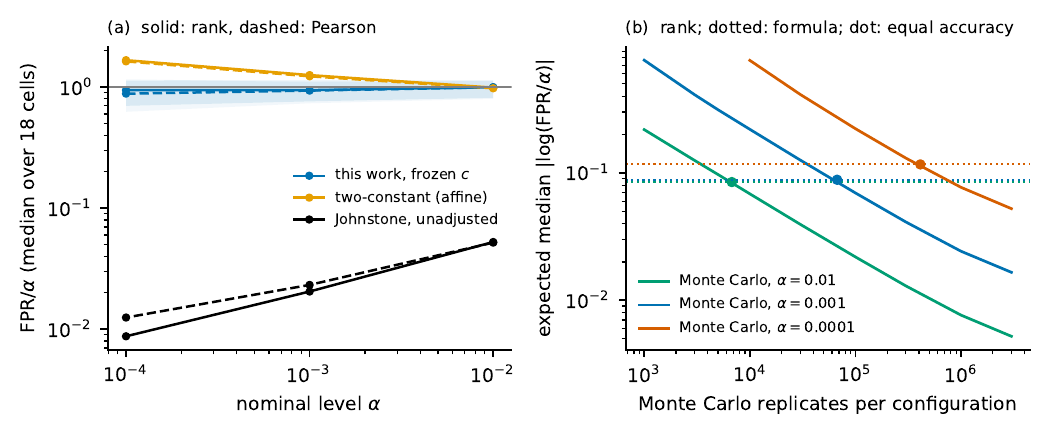}
 \Description{Two plots on logarithmic axes. The frozen formula remains close to nominal as the level decreases to one in ten thousand, the unadjusted threshold is strongly conservative, and the two-constant alternative becomes liberal. Monte Carlo requires increasingly large budgets to reach the formula's grid-level error at smaller nominal levels.}
 \caption{Far-tail comparison. Left: median level relative to nominal for the frozen formula,
 unadjusted threshold and a two-constant alternative; the band spans the frozen formula's
 configuration range. Right: expected observed Monte Carlo error under the continuous-null
 model, with the rank formula's error and approximate matching budgets marked.}
 \label{fig:tail}
\end{figure}

\rev{The correction is slightly conservative in the tail (Table~\ref{tab:tail}).
For ranks, median $\FPR/\alpha$ is $0.944$ at both $10^{-3}$ and $10^{-4}$.
Window length explains systematic spread: at $10^{-4}$, rank configurations with
$w=100$ give $0.70$--$0.81$ times nominal, versus $0.97$--$1.13$ at $w=400$.
Supplementary Notes S3 records the additional tail diagnostics.}

\rev{The rank budget $B_*\approx4\times10^5$ is a median description: its 95\%
uncertainty interval is $2\times10^5$--$1.2\times10^6$, and per-configuration budgets
span roughly $6\times10^4$--$2\times10^6$. Extrapolating reference NumPy timings to
$4\times10^5$ windows gives about 20 s, four minutes and 27 minutes at $(5,100)$,
$(20,200)$ and $(45,400)$. These implementation-specific costs exclude the observed
statistic; optimized or cached Monte Carlo thresholds can be cheaper. Platform,
batch and per-window measurements are in Supplementary Notes S3.}

\rev{A two-constant location-scale correction tested at $0.01$ becomes liberal in the
far tail: rank median levels are $1.26$ and $1.67$ times nominal at $10^{-3}$ and
$10^{-4}$, with individual configurations up to $3.3$. An affine Tracy--Widom law
using measured reference mean and variance underpredicts exceedances by factors
$1.25$, $1.6$ and $2.3$ at $10^{-2}$, $10^{-3}$ and $10^{-4}$. Its pilot-informed
specification is documented in Supplementary Notes S3. Quantile calibration performed
better here than matching the first two moments.}

\section{Applications and measured boundaries}
\label{sec:boundaries}
For continuous independent observations, the rank null is independent of marginal
distributions. Across normal, $t_5$, lognormal and uniform data the measured level
is $0.0104$--$0.0115$ at $K=10$ and $0.0106$--$0.0111$ at $K=30$, within Monte
Carlo noise. Gaussian Pearson data are calibrated on the tested grid, whereas
lognormal Pearson data reach $0.054$ at nominal $0.01$. Rank robustness therefore
does not justify transferring calibration to arbitrary Pearson margins.

The open NMR metabolomics study MTBLS1~\cite{mtbls1,salek2007} illustrates this
boundary, rather than confirming universal real-data calibration. It provides
$132$ retained samples and $220$ variables. The formula on its Pearson correlation
matrix gives a threshold $5.397$ compared with $5.493$ from 2000 column-wise
permutations (bootstrap 95\% interval $[5.451,5.529]$). The threshold difference
is only $1.7\%$, but the formula lies outside that interval and rejects about
$0.04$ of permutation-null matrices at nominal $0.01$. A moment-matching threshold
from the same permutations ($5.40$) misses similarly. A small relative threshold
difference can be a material calibration error when the tail is steep.

At nominal $0.01$, measured levels remain $0.0083$--$0.0120$ for tested wide
matrices up to $K/w=4$ and $K=640$. At $w=1000$--$2000$ they become mildly liberal,
$1.15$--$1.30$ times nominal at $K=10$ and $30$. Very small $K$ is conservative:
$0.0059$ at $(3,200)$ and $0.67$--$0.99$ times nominal for reference-grid $K=5$.
These are sampled configurations, not a proof of uniform accuracy over all intermediate
geometries. For $\alpha$ between $0.005$ and $0.05$, the wider tests support using
$K\ge8$ and $w$ up to about $640$; the far-tail evidence is restricted to
$5\le K\le45$, $100\le w\le400$.

Two further boundaries concern the input data rather than the geometry. The first is
that the calibration assumes the stated statistic is actually computed. Double sorting,
\texttt{argsort(argsort(x))}, gives arbitrary distinct ranks within ties instead of
Spearman's average ranks. Position-based ordering can add a shared component. On binary data some tested kernels raise the level towards one;
the size is platform-dependent. Average ranks avoid this particular implementation
defect. Discrete margins and all-constant columns still require care: a constant
column has undefined correlation and must be excluded. Discrete margins and
variable tie patterns require their own null calibration check.

The second is temporal dependence, which changes the null even if columns remain independent. On independent
AR(1) columns with coefficient $\varphi=0.5$, the rank test reaches level $0.92$
at $(K,w)=(30,400)$. The effective sample size of a mean,
$w(1-\varphi)/(1+\varphi)$, overcorrects: no alarms occur in $20\,000$ windows
from $\varphi=0.3$ in the initial tests. The effective size of a correlation,
$w(1-\varphi^2)/(1+\varphi^2)$~\cite{bartlett1946}, is a more relevant baseline.
An independent preregistered experiment finds the empirical length needed by the
threshold to be $0.92$--$1.00$ times the corresponding Bartlett length for
$\varphi\le0.5$ on $(K,w)\in\{(10,200),(20,100),(30,400)\}$, across both pipelines.
For ranks, the Bartlett calculation uses the autocorrelation of
the rank-transformed Gaussian process. This modest length error still leaves
levels $1.6$--$3.7$ times nominal at $\varphi=0.5$ in the three tested geometries.

\begin{figure}[H]
 \centering\includegraphics[width=\textwidth]{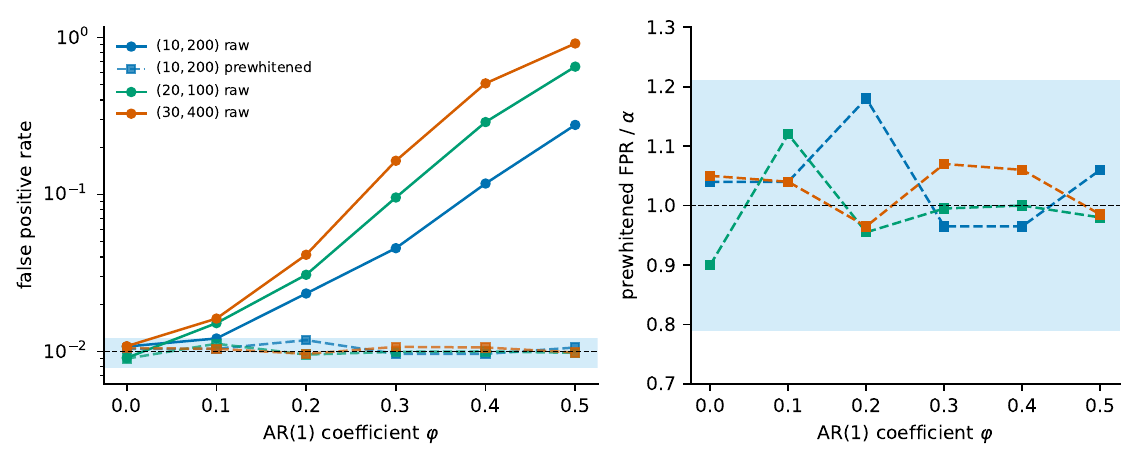}
 \Description{Raw rank-pipeline false-alarm rates rise sharply with the common AR(1) coefficient in three window geometries. After fitting and applying an AR(1) filter separately to each column, rates remain close to the nominal one percent level.}
 \caption{Raw and prewhitened rank-pipeline levels in the initial AR(1) experiment.
 The band is nominal $\pm3$ binomial standard errors at $20\,000$ windows per point.
 An independent run has a slightly wider range, $0.83$--$1.21$ times nominal.}
 \label{fig:prewhitening}
\end{figure}

Matched prewhitening is a measured remedy. We fit a lag-one autoregression by least
squares to each series, filter $x_t-\hat\varphi x_{t-1}$, then rank the residuals
and apply Eq.~\eqref{eq:threshold} with $w-1$ observations. The first experiment
gives $0.90$--$1.18$ times nominal over 18 AR(1) configurations
(Fig.~\ref{fig:prewhitening}); a later independent preregistered run gives
$0.83$--$1.21$ on the two pipelines. The latter covers three geometries and
$\varphi\in\{0,0.1,\ldots,0.5\}$, with $20\,000$ windows per point.
Prewhitening independent data loses at most $1.9$ percentage points of power
in the tested one-factor alternatives. Matching the filter is essential:
an AR(1) filter on MA(1) or AR(2) data leaves up to $19$ times nominal.
Order selection is not calibrated here, nor is heterogeneous dependence across
columns. These findings support checking residual dependence before screening.

\section{Practical use, limitations and conclusion}
The correction addresses one decision: whether the leading principal component exceeds
what independent noise would produce. It does not estimate the number of all meaningful
components. Table~\ref{tab:use} summarizes the measured
conditions for using Eq.~\eqref{eq:threshold}. Validate the complete pipeline on suitable
null data before using its decisions.

\begin{table}[H]
 \caption{Practical conditions for the screening threshold. The ranges describe measured
 evidence, not a guarantee for every intervening configuration.}
 \label{tab:use}\centering
 \begin{tabular}{p{0.25\textwidth}p{0.65\textwidth}}\toprule
 Input or decision & Supported use and required check \\\midrule
 Independent continuous data & Ranks give a marginal-distribution-free null. The wider
 tests at $\alpha=0.005$--$0.05$ support $K\ge8$ and $w$ up to about $640$. \\
 Rare false alarms & Evidence at $\alpha=10^{-4}$ covers $5\le K\le45$ and
 $100\le w\le400$; configuration-level errors remain visible. \\
 Pearson correlations & Gaussian inputs were calibrated on the tested grids. Skewed
 margins require their own null check; MTBLS1 fails nominal calibration. \\
 Ties or dependence & Use average ranks and remove constant columns; discrete-margin
 calibration still needs checking. For serial dependence, fit and check an appropriate filter
 and adjust $w$ for observations lost; an AR(1) filter worked in the tested AR(1)
 settings but did not calibrate MA(1) or AR(2) inputs. \\
 Repeated screening & A single-window level does not control errors across many overlapping
 windows. Add a policy for multiple testing and temporal overlap. \\
 \bottomrule
 \end{tabular}
\end{table}

The constant remains empirical and transfers less accurately to very small $K$,
long windows, and different window lengths. The nine-configuration Monte Carlo
comparison is inconclusive and includes four fitting geometries; the declared
new-shape grid is the stronger transfer test. Far-tail budget estimates include
finite evaluation noise and a continuous-null approximation. Real-data evidence
here is limited to the metabolomics calibration boundary.

Within these boundaries, the correction makes evidence for a common component easier to
interpret: the chosen nominal level is substantially closer to the realized false-alarm
rate than under the unadjusted threshold. \rev{At the 1\% level, the comparison
with 5,000 Monte Carlo draws was inconclusive. At the 5\% level, Monte Carlo had
lower observed error. The clearest computational benefit arises at small nominal
levels when the matrix dimensions change. At the 0.01\% level, the estimated
Monte Carlo budget for matching the rank formula's median observed error on the
reference grid was about 410,000 draws per geometry under the model in
Section~\ref{sec:budget}. A simulated threshold can be cached when the same
geometry is reused.}

\paragraph{Data and software availability.}
\rev{Code, manuscript sources and tabular evidence are in the
\href{https://github.com/avos-rnd/correlation-eigenvalue-calibration}{public repository}.
This document is the authors' preprint.
The \href{https://github.com/avos-rnd/correlation-eigenvalue-calibration/releases/download/aamlad-2026-review-20261013/paper1-calibration-artifacts.zip}{artifact ZIP},
\nolinkurl{paper1-calibration-artifacts.zip}, in the
\href{https://github.com/avos-rnd/correlation-eigenvalue-calibration/releases/tag/aamlad-2026-review-20261013}{October 2026 reviewer release}
contains retained simulation records, executed notebooks and checksums.
Its manifest records the limits: C1 window arrays were not retained, and R34
retained selected upper tails. MTBLS1 is available from MetaboLights.}

\paragraph{Disclosure of generative AI use.}
This work used extensive assistance from Claude (Anthropic, several model versions,
August--September 2026) through a coding agent. Under the authors' direction it
drafted and revised simulation and analysis code, executed cloud simulations,
prepared experimental designs and acceptance criteria, analysed stored outputs,
searched literature, and drafted manuscript text, tables and figures. Separate
instances of the same model reviewed code and designs before runs and audited outputs;
these checks share a model family and do not replace human review. OpenAI Codex
(October 2026) assisted with the present audit, revision around the PCA screening decision,
shortening, source packaging and
LNCS formatting. \rev{OpenAI coding-agent assistance (December 2026) contributed
to this manuscript revision, the redrawn graphical overview and verification.}
No new simulations were run for this adaptation. The human authors set the research
priorities and are responsible for approving the final submission and for verifying
all claims, numerical results, citations and AI-assisted material.

\paragraph{Disclosure of interests.}
The authors declare that they have no competing interests.

\bibliographystyle{splncs04}
\bibliography{refs}
\clearpage
\setcounter{section}{0}
\renewcommand{\thesection}{S\arabic{section}}
\renewcommand{\theHsection}{supp.\arabic{section}}
\setcounter{table}{0}
\renewcommand{\thetable}{S\arabic{table}}
\renewcommand{\theHtable}{supp.\arabic{table}}
\section*{Supplementary protocol and provenance notes}
These notes accompany \emph{Simulation-free calibration for detecting common
structure in correlation-based PCA}. They move protocol and provenance details
out of Sections 4--5 of the
main manuscript.
The preceding author-review snapshot is
\href{https://github.com/avos-rnd/correlation-eigenvalue-calibration/commit/b8755283f7f5cacd1b896963714ef0c0ec14075b}{b875528}.
No simulations, refits or other numerical experiments were performed for this
editorial change. Key conditions, results and validity limitations remain in the
main paper. Notation and reference-grid definitions follow its Section 2.

\section{Exploratory fit and later reference analyses}
\label{sec:fit}
The frozen constant $c=3.581$ was estimated before the reference-grid experiment.
The grid crossed $K\in\{5,10,14,20,30\}$ with
$w\in\{50,100,200,500,1000\}$, using $20\,000$ ranked Gaussian windows per
configuration. Nelder--Mead minimized the mean squared log level error at
$\alpha=0.01$. The loss is piecewise constant, so a minimizer is resolved only to
a few hundredths. The reported constant was then frozen.

Four subsequent evaluation geometries, $(5,100)$, $(5,200)$, $(30,100)$ and
$(30,200)$, overlap the exploratory grid. Their draws are fresh, not their
geometries. Eight of the thirty published-table comparison configurations also
overlap that grid. The nine new-grid geometries, $K\in\{7,16,37\}$ crossed with
$w\in\{130,320,640\}$, do not. Their criteria were recorded in the notebook before
the first run, without an independent version-control timestamp. Publishing that
notebook now does not create a retrospective registration.

The bootstrap and sensitivity analyses on the reference grid, including transfer
between its window lengths, reuse inspected samples; they are not preregistered
experiments. Their uncertainty intervals concern that later grid, not the original
exploratory fit. This caveat does not describe the separate new-grid validation.

At $\alpha=0.01$, CPU reference-grid errors are $0.087$, $0.098$ and $0.098$ at
$c=3.481$, $3.581$ and $3.681$. For $3.46\le c\le3.76$, the error stays between
$0.078$ and $0.107$, against a bootstrap standard deviation of about $0.022$.
This numerical flatness does not remove the window-length drift and realized-level
sensitivity reported in the main paper. Saved per-cell inputs are in
\nolinkurl{manuscript_aamlad/evidence/R33/c_sensitivity_r2_cells.csv}.

\section{Comparison chronology and corrected augmentation}
\label{sec:comparisons}
Before obtaining the published centring/scaling tables of Saccenti et al., we
had observed a liberal residual from idealized moment matching. The comparison is
independent of their fitted tables, but its qualitative expectation was informed
by those measurements. The main paper retains the thirty-cell result and the
comparison restricted to the tables' stated range.

Historical randomized-augmentation outputs contain an invalid unsorted-threshold
column. The reported error $L=0.31$ comes from the corrected rerun, not that
column. The invalid outputs remain labelled in the retained artifacts; they are
not evidence for the corrected result. The augmentation row of the main method
table comes from this separate corrected run; the other rows share their sample.

The \href{https://github.com/avos-rnd/correlation-eigenvalue-calibration/blob/main/manuscript_aamlad/SOURCE_MANIFEST.tsv}{source manifest}
records original tabular sizes and hashes. Complete retained execution
records are in the existing
\href{https://github.com/avos-rnd/correlation-eigenvalue-calibration/releases/download/aamlad-2026-review-20261013/paper1-calibration-artifacts.zip}{October reviewer artifact archive}.
It does not contain every generated sample: C1 window arrays were not retained,
and R34 saved selected upper tails.

\section{Far-tail protocol, diagnostics and timing}
\label{sec:tail}
Predictions were committed before the full far-tail runs, which used
$4\times10^6$ rank-null windows and $2\times10^6$ Gaussian Pearson-null windows
per reference configuration. However, one tail-shape hypothesis was reformulated
after a small pilot revealed biased moments in its initial implementation. This
part of the protocol was informed by pilot data.

The affine Tracy--Widom alternative initially used moments implied by the
two-constant location--scale variant. After the pilot it used measured reference
mean and variance. The hypothesis of agreement within $25\%$ at $\alpha=10^{-4}$
was rejected. The main paper reports its underprediction factors and the liberal
two-constant levels.

For ranks, median $\FPR/\alpha$ is $0.944$ at both $10^{-3}$ and $10^{-4}$, with
standard error about $0.025$, contradicting the hypothesized monotonic decline.
The median required constant does not grow ($3.66$ to $3.65$). Pearson median
ratios decline as reported in the main far-tail table. These are grid-level
observations, not uniform guarantees for intervening geometries.

NumPy timings used a two-vCPU Intel Xeon cloud machine, in batches of 1000. Per-window times in Table~\ref{tab:timing} include
generation, ranking, Gram computation and full symmetric eigendecomposition.
The threshold formula alone took about $9\,\mu$s. Saved summaries are in
\nolinkurl{manuscript_aamlad/evidence/R33/timing.csv}.

\begin{table}[H]
\caption{Recorded rank-null reference timings and linear budget extrapolations.
The last column extrapolates to $4\times10^5$ windows; it is not a separately
measured full-budget execution.}
\label{tab:timing}\centering
\begin{tabular}{rrrl}\toprule
$K$ & $w$ & Time per window & Approximate extrapolated time \\\midrule
5 & 100 & $0.056$ ms & 20 s \\
20 & 200 & $0.57$ ms & four minutes \\
45 & 400 & $4.0$ ms & 27 minutes \\\bottomrule
\end{tabular}
\end{table}

These implementation-specific costs exclude the observed statistic; optimization or
caching can reduce them. The 1\% comparison remains inconclusive, with Monte Carlo
better at 5\%; the timings establish no universal speedup.

\end{document}